\documentclass[11pt]{article}

\usepackage[letterpaper,margin=1in]{geometry}
\usepackage[T1]{fontenc}
\usepackage{lmodern,microtype,amsmath,amssymb,amsthm,mathtools,aliascnt}
\usepackage[dvipsnames]{xcolor}
\usepackage{enumitem,graphicx,booktabs,tabularx,array,framed}
\setlist[itemize,enumerate]{itemsep=1pt, topsep=4pt, parsep=0pt}

\usepackage{tikz}
\usepackage{todonotes}
\usetikzlibrary{arrows.meta,positioning,calc,fit,backgrounds}
\AtBeginDocument{\DeclareFontShape{T1}{lmr}{bx}{sc}{<->ssub*lmr/m/sc}{}}
\usepackage{xr-hyper}
\usepackage{hyperref}
\usepackage{cleveref}
\usepackage{xcolor}

\usepackage[most]{tcolorbox}

\input{after-eth-colors.tex}
\input{after-eth-boxes.tex}
\ExplSyntaxOn
\AddToHookNext{begindocument/end}{
  \cs_if_exist:NT \aftereth_original_link:nnn
    { \cs_set_eq:cN {hyper@link} \aftereth_original_link:nnn }
}
\ExplSyntaxOff

\definecolor{citationteal}{RGB}{57,112,116}
\hypersetup{colorlinks=true,citecolor=citationteal,linkcolor=black,urlcolor=citationteal,hypertexnames=false,
 pdfauthor={Madhumita Kundu, Daniel Lokshtanov, Fahad Panolan, M. S. Ramanujan, Saket Saurabh, Meirav Zehavi}}
\newtheorem{theorem}{Theorem}[section]

\newaliascnt{lemma}{theorem}
\newtheorem{lemma}[lemma]{Lemma}
\aliascntresetthe{lemma}
\newaliascnt{proposition}{theorem}

\aliascntresetthe{proposition}
\newaliascnt{corollary}{theorem}
\newtheorem{corollary}[corollary]{Corollary}
\aliascntresetthe{corollary}
\newaliascnt{claim}{theorem}

\aliascntresetthe{claim}
\newaliascnt{observation}{theorem}

\aliascntresetthe{observation}
\theoremstyle{definition}
\newaliascnt{definition}{theorem}

\aliascntresetthe{definition}
\newaliascnt{remark}{theorem}

\aliascntresetthe{remark}
\crefname{lemma}{Lemma}{Lemmas}
\crefname{theorem}{Theorem}{Theorems}
\crefname{proposition}{Proposition}{Propositions}
\crefname{corollary}{Corollary}{Corollaries}
\crefname{claim}{Claim}{Claims}
\crefname{observation}{Observation}{Observations}
\crefname{definition}{Definition}{Definitions}
\crefname{remark}{Remark}{Remarks}
\newcommand{\OO}{\mathcal{O}}

\setlist{itemsep=3pt,topsep=5pt,leftmargin=2em}
\tikzset{
 proofbox/.style={draw,rounded corners=2pt,align=center,inner sep=7pt,font=\small},
 proofarrow/.style={-{Stealth[length=2mm]},line width=.55pt},
 vertex/.style={circle,draw,inner sep=0pt,minimum size=5.5mm,font=\small},
 prooflabel/.style={font=\small,align=center}}

\usepackage{caption}
\usepackage{etoolbox}
\AtBeginEnvironment{definition}{\color{black}}

\newcommand{\DFVS}{{\sc Directed Feedback Vertex Set}}
\newcommand{\dfvs}{{\sc DFVS}}
\newcommand{\SC}{{\sc Set Cover}}
\newcommand{\WK}{\mathsf{WK}[1]}
\newcommand{\pw}{\operatorname{pw}}
\newcommand{\mcF}{\mathcal F}
\newcommand{\leadstoarrow}{\mathrel{\leadsto}}
\tikzset{vertex/.style={circle,draw,inner sep=1.2pt,minimum size=6mm,font=\small}, arc/.style={-{Latex[length=1.7mm]},semithick}, crossarc/.style={arc,blue!65!black}, digon/.style={{Latex[length=1.5mm]}-{Latex[length=1.5mm]},semithick}}

\title{Directed Feedback Vertex Set has No Polynomial Kernel}
\author{%
Madhumita Kundu\thanks{Ben-Gurion University of the Negev, Be'er Sheva, Israel. Email: \texttt{madhumit@post.bgu.ac.il}, \texttt{meiravze@bgu.ac.il}.}
\qquad
Daniel Lokshtanov\thanks{University of California, Santa Barbara, USA. Email: \texttt{daniello@ucsb.edu}.}
\qquad
Fahad Panolan\thanks{School of Computer Science, University of Leeds, Leeds, UK. Email: \texttt{F.Panolan@leeds.ac.uk}.}
\\[.6em]
M.~S. Ramanujan\thanks{University of Warwick, Coventry, UK. Email: \texttt{R.Maadapuzhi-Sridharan@warwick.ac.uk}.}
\qquad
Saket Saurabh\thanks{The Institute of Mathematical Sciences, HBNI, Chennai, India, and University of Bergen, Bergen, Norway. Email: \texttt{saket@imsc.res.in}.}
\qquad
Meirav Zehavi\footnotemark[1]
}
\date{}
\hypersetup{pdftitle={Directed Feedback Vertex Set has No Polynomial Kernel},pdfsubject={Kernelization lower bounds and Turing kernelization}}
\begin{document}
\pagenumbering{roman}
\maketitle
\begin{abstract}

We give a polynomial parameter transformation from \SC\ parameterized by universe size to \DFVS\ parameterized by solution size $k$. The reduction proves $\WK$-hardness for \DFVS\ even on bipartite oriented graphs of maximum total degree three supplied with a packing of $k$ vertex-disjoint directed cycles, a feedback vertex set of size $k+1$, and a path decomposition of width at most $10k+4$. Consequently, under these restrictions, there is no polynomial compression for this problem unless $\mathsf{NP}\subseteq\mathsf{coNP}/\mathsf{poly}$, and no polynomial Turing kernel unless every problem in $\WK$ admits one. This settles one of the oldest open questions in kernelization.
\end{abstract}

\clearpage
\pagenumbering{arabic}
\section{Introduction}

Since Chen, Liu, Lu, O'Sullivan, and Razgon~\cite{CLLOR} proved in
2008 that \DFVS\ is fixed-parameter tractable, the question of whether
it admits a polynomial kernel when parameterized by solution size has
been one of the central open problems in kernelization. It appeared
on the open-problem lists at WorKer 2010, the 2014 FPT School in
B\k{e}dlewo, and the 2017 school in Tel
Aviv~\cite{WorKer10,Bedlewo14,Saurabh17}. It heads the list of open
problems in the monograph of Fomin, Lokshtanov, Saurabh, and
Zehavi~\cite[Appendix~A]{FLSZ19}. When participants at the
kernelization session of FPT Fest 2023 were asked to rank the open
problems in the field, they ranked this one first~\cite{Jansen26}.

In this paper, we resolve this question. We obtain a negative answer unless $\mathsf{NP}\subseteq\mathsf{coNP}/\mathsf{poly}$. We also prove that \DFVS\ is $\WK$-hard. Thus a polynomial Turing kernel for \DFVS\ would give one for every problem in $\WK$.

Let us recall that a \emph{directed feedback vertex set} of a digraph $D$ is a set $X\subseteq V(D)$ such that $D-X$ is acyclic.
\begin{afterethproblem}{\DFVS}
\textbf{Input.} A digraph $D$ and a nonnegative integer $k$.\\
\textbf{Question.} Does $D$ have a directed feedback vertex set of size at most $k$?\\
\textbf{Parameter.} $k$.
\end{afterethproblem}

The lower bounds hold even when the input includes $k$ vertex-disjoint directed cycles and a feedback vertex set of size $k+1$. The optimum is then either $k$ or $k+1$. The question is whether we can choose one vertex from each given cycle so as to meet every directed cycle in the graph.

Our reduction is from \SC\ parameterized by the size of its universe. A \emph{polynomial parameter transformation} is a polynomial-time reduction that bounds the new parameter by a polynomial in the original parameter.
\begin{afterethhighlight}{Main result}
\begin{theorem}\label{thm:main}
There is a polynomial parameter transformation from \SC\ parameterized by universe size $n$ to \DFVS\ with parameter $k\leq 6n^2+n+2$ on bipartite oriented graphs of maximum total degree three. The transformation also supplies
\begin{enumerate}
\item a packing of $k$ vertex-disjoint directed cycles,
\item a directed feedback vertex set of size $k+1$, and
\item a path decomposition of the underlying undirected graph of width at most $10k+4$.
\end{enumerate}
In particular, the restricted problem is $\WK$-hard.
\end{theorem}
\end{afterethhighlight}

A \emph{polynomial compression} may output an equivalent instance of any fixed language, provided its encoding length is polynomial in $k+1$. A \emph{polynomial Turing kernel} may make adaptive queries to a fixed parameterized problem, with the same bound on the encoding length of each query~\cite{HKSWW}. Both procedures run in polynomial time.

\begin{corollary}\label{cor:main}
Under the restrictions of Theorem~\ref{thm:main}, \dfvs\ admits no polynomial compression unless $\mathsf{NP}\subseteq\mathsf{coNP}/\mathsf{poly}$. If it admits a polynomial Turing kernel, then every problem in $\WK$ admits a polynomial Turing kernel.
\end{corollary}
\begin{proof}
A polynomial compression composed with our reduction would give a polynomial compression for \SC\ parameterized by universe size, contrary to the lower bound of Dom, Lokshtanov, and Saurabh~\cite{DLS} in its compression form~\cite[Theorem~19.7]{FLSZ19}.  For the second claim, every problem in $\WK$ reduces to this version of \SC\ by a polynomial parameter transformation~\cite{HKSWW}. Composing the two transformations with a polynomial Turing kernel for restricted \dfvs\ preserves polynomial running time and bounds each oracle query by a polynomial in the original parameter.
\end{proof}

The same lower bounds hold on strongly connected Eulerian bipartite oriented graphs. In this case all but one vertex have total degree at most four, and we again give the cycle packing, the feedback vertex set of size $k+1$, and a path decomposition of width at most $10k$.

\subsection*{Related work}

On planar digraphs, Sheng and Xiao~\cite{SX26} gave a deterministic kernel
for \dfvs\ with $\OO(k^{66}\log^2 k)$ vertices and arcs. At the degree
bound in Theorem~\ref{thm:main}, planarity has an even stronger consequence.
Bai, Cao, and Xiao~\cite{BCX26} showed that \dfvs\ is polynomial-time
solvable on planar digraphs of maximum total degree three. Without the
planarity assumption, they proved $\mathsf{NP}$-completeness at the same
degree bound.
Their hardness proof replaces each vertex by a directed path, attaching
incoming arcs before outgoing arcs. We use the same degree-reduction idea
and order the attachments along each path according to a path decomposition
to control the width of the resulting graph.

Another way to obtain a polynomial kernel is to bound the length of the
cycles that must be hit. For each fixed $d\geq 2$, Dirks et al.~\cite{DGGMS}
gave a polynomial kernel for \dfvs\ on digraphs in which every induced
directed cycle has length at most $d$. If the maximum degree is also fixed,
their kernel has $\OO(k)$ vertices. Cycle packings give a different way to
bound the size of a solution. Reed, Robertson,
Seymour, and Thomas~\cite{RRST} proved that the minimum size of a directed
feedback vertex set is bounded by a function of the maximum number of
vertex-disjoint directed cycles. In our instances the given packing and
feedback vertex set determine the optimum to within one, while the cycles
in the packing can be arbitrarily long.

For undirected \textsc{Feedback Vertex Set}, Iwata~\cite{Iwata} gave a
kernel with $2k^2+k$ vertices and $4k^2$ edges. The undirected problem
also gives a structural parameter for the directed one. Bergougnoux
et al.~\cite{BEGOR} gave a kernel for \dfvs\ with $\OO(f^4)$ vertices,
where $f$ is the minimum number of vertices whose deletion leaves a forest
in the undirected multigraph obtained by forgetting arc directions.
Lokshtanov et al.~\cite{LRSSZ}
gave a kernel of size polynomial in $k+|M|$ whenever deleting $M$ leaves
an underlying undirected graph of treewidth at most a fixed constant
$\eta$. Our hard instances come with a path
decomposition of width $\OO(k)$, so even including that width in the
parameter preserves the compression lower bound.

In independent work, Koana and Kumabe~\cite{KK} obtained the compression
lower bound by combining a list of $3$-CNF formulas into one \dfvs\
instance that is positive exactly when some formula is satisfiable. In
their construction the leaves of a single selector represent the input
formulas. We use one selector for each set to be chosen, and the chosen
sets must together cover the universe. This gives a polynomial parameter
transformation from \SC\ parameterized by universe size and hence
$\WK$-hardness even with both certificates.

\subsection{Proof overview}
Let $U$ be an $n$-element universe and let $\mcF$ be a nonempty family of subsets of $U$. We want to choose at most $\ell$ sets that cover $U$. We may assume $1\leq\ell\leq n$ and allow repeated choices. The family may contain $2^n$ distinct sets. The digraph may contain a vertex for every input set, but its deletion budget must be polynomial in $n$. For each choice we build a selector whose leaves represent the sets. Every feedback vertex set within the selector's budget leaves at least one leaf reachable from its root. For each prescribed leaf, there is a feedback vertex set of the same size that leaves only that leaf reachable.

\emph{Choosing a set.}
Take a complete binary tree of height $h=\lceil\log_2|\mcF|\rceil$, with one leaf for each set, repeating a set to fill the last level if necessary. In place of each tree edge, the selector has two directed paths of length two from the parent to the child. All parents at a level share five disjoint directed cycles. For each parent, the four internal vertices on its routes to its two children lie on four different cycles. The fifth cycle is a digon, with one vertex for each side. At budget $5h$ we must delete exactly one vertex from each cycle, so all tree vertices survive. If a parent lost all four routes, the four deletions on the first four cycles would be fixed. On the side whose digon vertex survives, a cross arc leads from the part of the first cycle before its deletion to the part of the second cycle after its deletion. The surviving digon vertex gives a return path, leaving a directed cycle. Thus every parent still reaches a child, and the root reaches some leaf.

Conversely, fix a path to a prescribed leaf. At each parent on this path we cut both routes to the other child and delete the digon vertex on that side. On the chosen side we cut the two cycles just beyond their exits to the chosen child. Both routes from the parent now lead to that child. These cuts also break every cycle on the chosen side. Any cross arc reachable from the start of the first cycle either ends at the cut on the second cycle or enters before it and cannot reach the return path. Applying these five deletions at every level leaves only the prescribed leaf reachable from the root.

\emph{Enforcing coverage.}
We take one selector for each of the $\ell$ choices. For each element $e$ and selector $t$, we introduce a Boolean variable $a_{e,t}$. Setting $a_{e,t}$ to true requires the set chosen in position $t$ to contain $e$. Consider the vertex $q_{e,t}$ representing the value true. We add an arc from $q_{e,t}$ to the root of selector $t$, and an arc back to $q_{e,t}$ from every leaf whose set omits $e$. If $q_{e,t}$ survives, every leaf reachable from that root must therefore represent a set containing $e$. Otherwise the path to the leaf and the two added arcs form a directed cycle.

At the prescribed budget, a Boolean constraint graph forces some $q_{e,t}$ to survive for each $e$. It uses one disjoint digon per literal occurrence. The surviving endpoint gives the value of the variable. Further digons enforce agreement between occurrences. For each clause, a directed cycle through the endpoints that falsify its literals forces at least one literal to be true. Now choose \emph{any} reachable leaf in each selector. For every element $e$, the selector of a surviving $q_{e,t}$ gives a set containing $e$, so these choices cover $U$. Conversely, given a cover, we leave just its chosen leaf reachable in each selector and set $a_{e,t}$ to true exactly when the chosen set contains $e$. Each selector and the Boolean graph are then acyclic, and no path entering a selector can return to the Boolean graph.

\emph{Certifying the optimum to within one.}
We include an extra variable $s$ in every coverage clause $(s\vee a_{e,1}\vee\cdots\vee a_{e,\ell})$ and force $s$ to be false by the clause $(\neg s\vee\neg s)$. The $L=n(\ell+1)+2$ occurrence digons and the $5h\ell$ selector cycles give the packing of $K=5h\ell+L$ cycles. At budget $K$ the argument above applies. With one extra deletion, we can set $s$ to true and every $a_{e,t}$ to false. All vertices $q_{e,t}$ are then deleted, and the only surviving clause cycle is the digon for $(\neg s\vee\neg s)$. Deleting either endpoint breaks it. Together with the deletions for an arbitrary leaf in each selector, this gives a feedback vertex set of size $K+1$.

\emph{Bounding width and degree.}
We build the path decomposition by visiting the leaves of each selector from left to right. At each depth a bag needs only six fixed vertices and a constant number of vertices for each of two consecutive parents. Concatenating the selector decompositions and adding all $2L$ Boolean vertices to every bag gives width at most $24h+2L\leq 5K$. To reduce the degree, we replace each vertex by two directed paths meeting at a center, one collecting its incoming arcs and one distributing its outgoing arcs. Every traversal passes through the center. Thus deleting a center has the effect of deleting the original vertex, and vertex-disjoint cycles lift to vertex-disjoint cycles. Ordering the attachments along each path by their appearance in the decomposition lets us keep just the current attachment of each type between successive steps. Subdividing every arc once gives a bipartite oriented graph of maximum total degree three and width at most $10K+4$.

\section{Preliminaries}\label{sec:preliminaries}

For every positive integer $m$, we write $[m]\coloneqq\{1,\ldots,m\}$. We also write $[0]\coloneqq\emptyset$. For a digraph $D$, we write $V(D)$ and $A(D)$ for its vertex and arc sets, respectively, and $u\to v$ for an arc from $u$ to $v$. For a set $X$ of vertices, $D-X$ denotes the digraph obtained from $D$ by deleting the vertices in $X\cap V(D)$ and all arcs incident with them. The \emph{indegree} $d_D^-(v)$ and \emph{outdegree} $d_D^+(v)$ of a vertex $v$ are the numbers of arcs entering and leaving $v$, respectively. Its \emph{total degree} is $d_D^-(v)+d_D^+(v)$.

A \emph{directed path} is a sequence $v_0,\ldots,v_\ell$ of distinct vertices such that $v_i\to v_{i+1}$ is an arc for every $0\leq i<\ell$. Its \emph{length} is $\ell$, and we allow $\ell=0$. A vertex $v$ is \emph{reachable} from a vertex $u$ if there is a directed path from $u$ to $v$. A \emph{directed cycle} consists of a directed path $v_0,\ldots,v_{\ell-1}$, where $\ell\geq 1$, together with the arc $v_{\ell-1}\to v_0$. A directed cycle on two vertices is a \emph{digon}, denoted $u\leftrightarrow v$. A digraph is \emph{acyclic} if it contains no directed cycle. A \emph{cycle packing} is a collection of pairwise \emph{vertex-disjoint} directed cycles, meaning that no vertex belongs to two cycles in the collection. The size of a cycle packing is its number of cycles.

A \emph{complete binary tree of height $h$} is a rooted tree in which every internal vertex has exactly two children and every leaf is at distance $h$ from the root.

An \emph{underlying undirected graph} of a digraph $D$ has vertex set $V(D)$, with distinct vertices $u$ and $v$ adjacent whenever $D$ contains an arc in either direction between them. A \emph{path decomposition} of an undirected graph $G$ is a sequence $(B_1,\ldots,B_t)$ of subsets of $V(G)$, called \emph{bags}, with $t\geq 1$, satisfying the following conditions. Every vertex belongs to at least one bag, both endpoints of every edge belong to a common bag, and, for every vertex $v$, the indices $i$ with $v\in B_i$ form an interval. The \emph{width} of the decomposition is $\max_{i\in[t]}|B_i|-1$. The \emph{pathwidth} of $G$ is the minimum width of a path decomposition of $G$. For a digraph $D$, we write $\pw(D)$ for the pathwidth of its underlying undirected graph.

\paragraph{$\WK$-hardness.}
A polynomial parameter transformation (PPT) from a parameterized
problem $\Pi_1$ to a parameterized problem $\Pi_2$ is a polynomial-time
algorithm that maps an instance $(x,k)$ of $\Pi_1$ to an equivalent
instance $(x',k')$ of $\Pi_2$, such that $k'\leq k^{O(1)}$.
The class $\WK$ consists of all parameterized problems that admit a PPT to the Weighted Satisfiability problem for $d$-CNF formulas, parameterized by $k\log n$, for some fixed constant $d$. Here, $n$ denotes the number of variables, and the question is whether the formula admits a satisfying assignment of Hamming weight exactly $k$.
A parameterized problem $\Pi$ is called
$\WK$-hard if every problem in $\WK$
admits a PPT to $\Pi$.

\section{The selector}

A \emph{selector} is a rooted digraph with designated leaves and the reachability properties stated in Lemma~\ref{lem:selector}. We give an explicit construction below. Lemma~\ref{lem:selector} proves that the construction has the required properties, and Lemma~\ref{lem:pw} bounds its pathwidth.

\paragraph{Construction of the selector.} Let $h\geq 0$ be an integer, and let $T$ be a complete binary tree of height $h$ with root $r$ and leaves $w_1,\ldots,w_{2^h}$ in left-to-right order. The \emph{selector} $H$ is the rooted digraph constructed from $T$ as follows. It contains all vertices of $T$, with $r$ as its root and $w_1,\ldots,w_{2^h}$ as its designated leaves. If $h=0$, then $H$ consists only of $r=w_1$. For $h\geq 1$, we construct $H$ one depth at a time. At each depth we use fresh auxiliary vertices. Fix a depth $d<h$, and let $p_1,\ldots,p_M$ be the vertices of $T$ at depth $d$ in left-to-right order, where $M\coloneqq 2^d$. For each $i\in[M]$, let $c_i^0$ and $c_i^1$ be the left and right children of $p_i$, respectively. For each $b\in\{0,1\}$, we replace the edge $p_ic_i^b$ with two directed paths, $p_i\to x_i^b\to c_i^b$ and $p_i\to u_i^b\to c_i^b$, where $x_i^b$ and $u_i^b$ are new vertices.

\begin{figure}[htbp]
\centering
\begin{tikzpicture}[x=1.02cm,y=1cm]
\foreach \x/\a/\b in {0/{a_0}/{b_0},1/{x_1}/{u_1},2/{y_1}/{v_1},3/{x_2}/{u_2},4/{y_2}/{v_2}}{
 \node[vertex] (a\x) at (\x,1.1) {$\a$};
 \node[vertex] (b\x) at (\x,-.35) {$\b$};
}
\foreach \i/\j in {0/1,1/2,2/3,3/4}{\draw[arc] (a\i)--(a\j);\draw[arc] (b\i)--(b\j);}
\draw[arc] (a4.north) -- ++(0,.38) -| (a0.north);
\draw[arc] (b4.south) -- ++(0,-.38) -| (b0.south);
\foreach \i/\j in {0/2,2/4}{\draw[crossarc] (a\i)--(b\j);}
\node[vertex] (z) at (-.65,.38) {$z$};
\draw[crossarc] (b0)--(z);\draw[crossarc] (z)--(a0);
\node[font=\small] at (2,-1.18) {(a) One ring pair, $M=2$};
\begin{scope}[shift={(7.1,.35)},x=.83cm,y=.83cm]
\node[vertex] (p) at (0,1.7) {$p_i$};
\foreach \x/\name/\lab in {-1.65/x0/{x_i^0},-.55/u0/{u_i^0},.55/x1/{x_i^1},1.65/u1/{u_i^1}}{\node[vertex] (\name) at (\x,0) {$\lab$};\draw[arc] (p)--(\name);}
\node[vertex] (c0) at (-1.1,-1.5) {$c_i^0$};\node[vertex] (c1) at (1.1,-1.5) {$c_i^1$};
\foreach \n/\c in {x0/c0,u0/c0,x1/c1,u1/c1}{\draw[arc] (\n)--(\c);}
\node[font=\small] at (0,-2.13) {(b) Tree attachments};
\end{scope}
\end{tikzpicture}
\caption{The selector at one depth. In (a) the branch superscript is omitted; black arcs form the two rings and blue arcs are the cross and return arcs. Two copies, for $b=0,1$, are joined by the digon on $z_0,z_1$. Panel (b) shows all arcs between a parent, its four ring vertices, and its children.}
\label{fig:selector}
\end{figure}
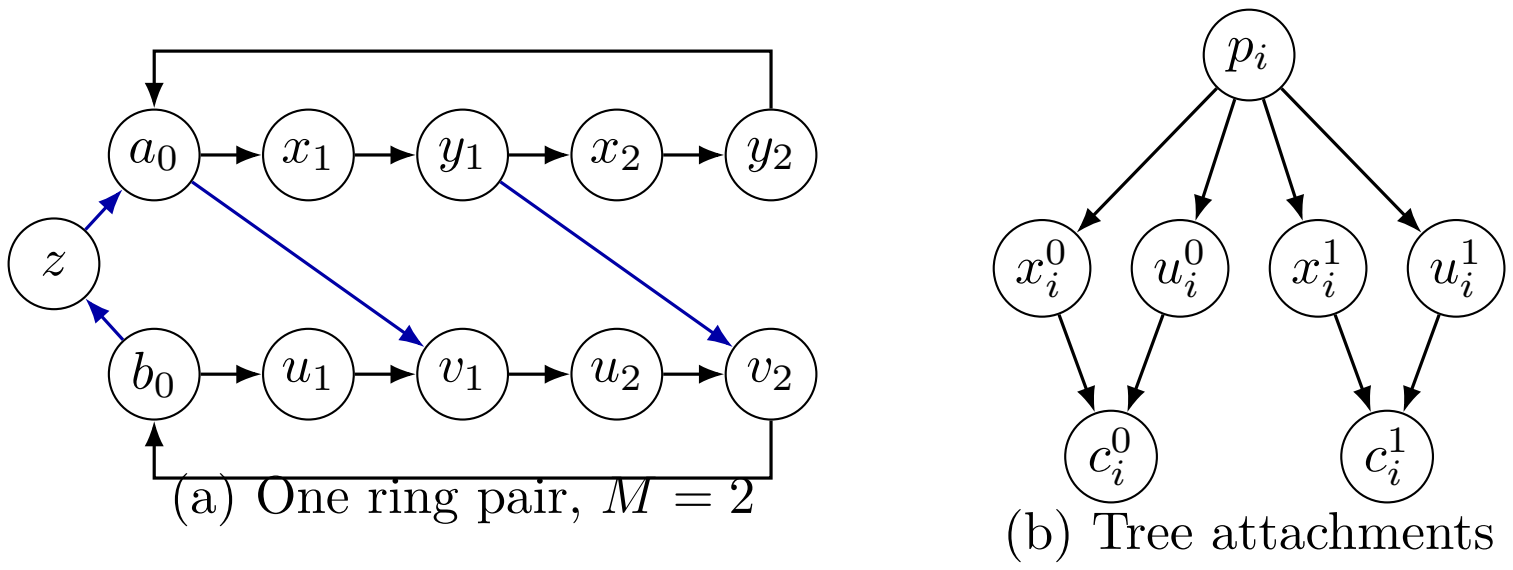

For each $b\in\{0,1\}$, we place $x_1^b,\ldots,x_M^b$ on a directed cycle $A^b$ and $u_1^b,\ldots,u_M^b$ on a directed cycle $B^b$. These cycles have the following cyclic orders.
\begin{align*}
A^b&: a_0^b\to x_1^b\to y_1^b\to\cdots\to x_M^b\to y_M^b\to a_0^b,\\
B^b&: b_0^b\to u_1^b\to v_1^b\to\cdots\to u_M^b\to v_M^b\to b_0^b.
\end{align*}
For each $b\in\{0,1\}$, we let $y_0^b\coloneqq a_0^b$ and add the cross arc $y_{i-1}^b\to v_i^b$ from $A^b$ to $B^b$ for every $i\in[M]$. We also introduce a digon $z_0\leftrightarrow z_1$ on two new vertices and, for each $b\in\{0,1\}$, add the return path $b_0^b\to z_b\to a_0^b$ from $B^b$ to $A^b$. Figure~\ref{fig:selector} sketches one layer.

\paragraph{Construction time.} At depth $d$, we construct the gadget and list its four ring cycles and its digon in $\OO(2^d)$ time. Summing over $0\leq d<h$, we obtain $H$ and the list of $5h$ cycles in $\OO(2^h)$ time.

\begin{lemma}\label{lem:selector}
Let $h\geq 0$ be an integer, and let $H$ be the selector constructed above from a complete binary tree of height $h$. Its root $r$ has indegree zero, its $2^h$ designated leaves have outdegree zero, and the following properties hold.
\begin{enumerate}
\item The $5h$ directed cycles listed in the construction are pairwise vertex-disjoint.
\item If $X$ is a feedback vertex set of $H$ with $|X|\leq 5h$, then $r\notin X$ and at least one designated leaf is reachable from $r$ in $H-X$.
\item For every designated leaf $w$, there is a feedback vertex set $X_w$ of $H$ of size $5h$ such that $w$ is the unique designated leaf reachable from $r$ in $H-X_w$.
\end{enumerate}
We can construct $H$ and the cycle packing in~(1) in $\OO(2^h)$ time. Given a designated leaf $w$, we can construct $X_w$ in the same time.
\end{lemma}
\begin{proof}
By construction, $r$ has indegree zero and every designated leaf has outdegree zero. For $h=0$, the empty packing and the empty feedback vertex set satisfy~(1)--(3), since $r=w_1$ is reachable from itself. Assume $h\geq 1$.

At each depth $d<h$, the four cycles $A^0,B^0,A^1,B^1$ and the digon $z_0\leftrightarrow z_1$ are pairwise vertex-disjoint. Since different depths use distinct auxiliary vertices, these cycles form a packing of size $5h$, proving~(1). Now let $X$ be a feedback vertex set of $H$ with $|X|\leq 5h$. Since $X$ meets each of the $5h$ packed cycles, it contains exactly one vertex from each cycle and no other vertices. In particular, every tree vertex survives in $H-X$.

To prove~(2), fix a parent $p_i$ and suppose that neither of its children is reachable from $p_i$ in $H-X$. Since both children survive, $X$ must contain the internal vertex of each of the four length-two paths from $p_i$ to its children. Thus $x_i^0,u_i^0,x_i^1,u_i^1\in X$. Let $b\in\{0,1\}$ be the index for which $z_b\notin X$. The only deleted vertices on $A^b$ and $B^b$ are $x_i^b$ and $u_i^b$, respectively. Hence the directed cycle
\[
a_0^b\leadstoarrow y_{i-1}^b\to v_i^b\leadstoarrow b_0^b\to z_b\to a_0^b
\]
survives in $H-X$, a contradiction. Thus every parent reaches at least one of its children in $H-X$. Applying this fact at each successive depth gives a designated leaf reachable from $r$.

For~(3), fix a designated leaf $w$ and consider the path from $r$ to $w$ in $T$. At each depth $d<h$, let $p_i$ be the vertex on this path and let $c_i^b$ be its child on the path. Let $X_w$ consist of the following five vertices from each such depth:
\[
x_i^{1-b},\qquad u_i^{1-b},\qquad y_i^b,\qquad v_i^b,\qquad z_{1-b}.
\]
Since distinct depths use distinct auxiliary vertices, $|X_w|=5h$. In $H-X_w$, the only out-neighbors of $p_i$ are $x_i^b$ and $u_i^b$. Since $y_i^b$ and $v_i^b$ are deleted, the only out-neighbor of either vertex in $H-X_w$ is $c_i^b$. It follows by induction on $d$ that the vertex at depth $d$ on the prescribed path is the unique tree vertex at that depth reachable from $r$ in $H-X_w$. Taking $d=h$ proves that $w$ is the unique reachable leaf.

It remains to prove that $H-X_w$ is acyclic. Any directed path that leaves a depth gadget enters a child at the next depth and cannot return to that gadget. Thus every directed cycle lies within a single depth gadget. Fix a depth $d<h$, and let $p_ic_i^b$ be the edge of the prescribed path at that depth. Deleting $z_{1-b}$ separates the two branches within the gadget. In branch $1-b$, the deletions of $x_i^{1-b}$ and $u_i^{1-b}$ break both rings. Every remaining arc between the rings goes from $A^{1-b}$ to $B^{1-b}$, so this branch is acyclic.

In branch $b$, deleting $y_i^b$ and $v_i^b$ breaks both rings. Since the cross arcs go from $A^b$ to $B^b$, any surviving directed cycle must use the return path $b_0^b\to z_b\to a_0^b$. To reach $b_0^b$ from $a_0^b$, the cycle would have to follow $A^b$ to a cross arc $y_{j-1}^b\to v_j^b$. Since $y_i^b$ is deleted, only cross arcs with $j\leq i$ can be reached in this way. If $j=i$, the endpoint $v_i^b$ is deleted. If $j<i$, the directed segment of $B^b$ from $v_j^b$ to $b_0^b$ contains $v_i^b$. Hence no such cycle survives, and $X_w$ is a feedback vertex set.

Given $w$, we obtain $X_w$ in $\OO(2^h)$ time by tracing the path from $w$ to $r$ in $T$ and listing the five prescribed vertices at each depth below $h$.
\end{proof}

\begin{lemma}\label{lem:pw}
Let $H$ be the selector constructed above from a complete binary tree of height $h$. The underlying undirected graph of $H$ admits a path decomposition of width at most $24h$, constructible in $\OO((h+1)2^h)$ time.
\end{lemma}
\begin{proof}
For each depth $d<h$ and index $i\in[2^d]$, let $P_{d,i}$ contain the tree vertex $p_i$ and the eight vertices $x_i^b,y_i^b,u_i^b,v_i^b$ for $b\in\{0,1\}$. Let $Z_d$ contain the six vertices $a_0^b,b_0^b,z_b$ for $b\in\{0,1\}$. For the $j$-th leaf, define $i_d(j)\coloneqq \lceil j/2^{h-d}\rceil$, the index of its ancestor at depth $d$. We use the bags
\[
B_j\coloneqq \{w_j\}\cup\bigcup_{d<h}\bigl(Z_d\cup P_{d,i_d(j)}\cup P_{d,i_d(j)+1}\bigr),\qquad j\in[2^h],
\]
where $P_{d,2^d+1}\coloneqq \emptyset$. Since $|Z_d|=6$ and $|P_{d,i}|\leq 9$, each depth contributes at most $6+2\cdot 9=24$ vertices to a bag. Thus $|B_j|\leq 1+24h$. Each set $Z_d$ appears in every bag, while each $P_{d,i}$ appears on the contiguous interval of leaf indices $j$ with $i_d(j)\in\{i-1,i\}$. A leaf appears in exactly one bag. Within a depth gadget, the endpoints of an arc lie in one block, in consecutive blocks, or include a vertex of $Z_d$. Consecutive blocks $P_{d,i}$ and $P_{d,i+1}$ occur together in every bag with $i_d(j)=i$. For an arc from a vertex in $P_{d,i}$ to a child of $p_i$, choose a leaf $w_j$ in the subtree rooted at that child. Then $B_j$ contains $P_{d,i}$ and also the child, either as $w_j$ itself or as a vertex of the block for its depth. Thus the bags cover every arc and form a path decomposition. There are $2^h$ bags, each of which we can list in $\OO(h+1)$ time, so constructing the decomposition takes $\OO((h+1)2^h)$ time.
\end{proof}

\section{Boolean constraint graphs}

Let us describe the construction of the Boolean constraint graph. Let $\Phi$ be a CNF formula with $L$ literal occurrences, indexed by $[L]$. We assume that each clause has at least two literal occurrences and allow repeated occurrences of the same literal within a clause. For each $i\in[L]$, the \emph{Boolean constraint graph} $J(\Phi)$ contains two vertices $t_i$ and $f_i$ joined by the \emph{occurrence digon} $t_i\leftrightarrow f_i$. Keeping $t_i$ represents assigning true to the variable at occurrence $i$, and keeping $f_i$ represents assigning false. For each variable, we order its occurrences arbitrarily. If $i$ and $j$ are consecutive in this order, we add the \emph{consistency digons} $t_i\leftrightarrow f_j$ and $f_i\leftrightarrow t_j$.

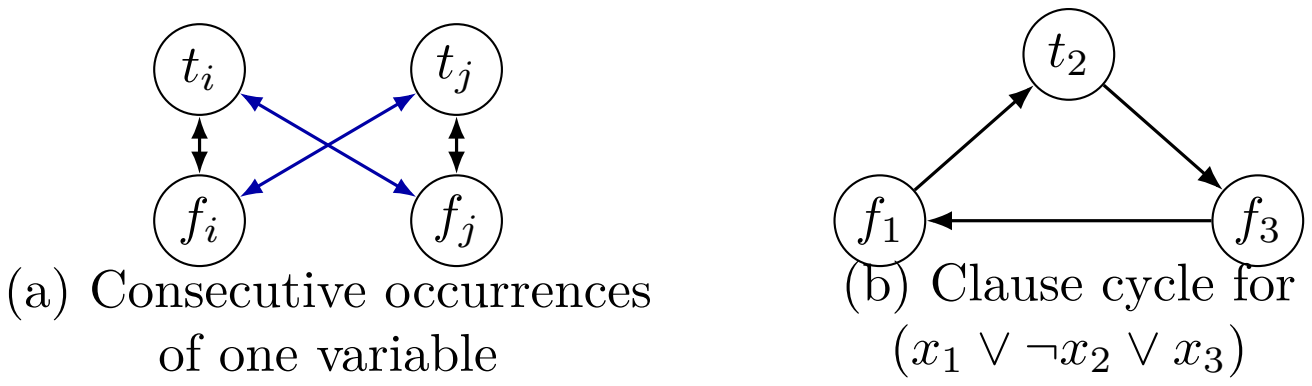
\begin{figure}[t]
\centering
\begin{tikzpicture}[x=1cm,y=1cm]
\node[vertex] (t1) at (0,1) {$t_i$};\node[vertex] (f1) at (0,0) {$f_i$};
\node[vertex] (t2) at (1.7,1) {$t_j$};\node[vertex] (f2) at (1.7,0) {$f_j$};
\draw[digon] (t1)--(f1);\draw[digon] (t2)--(f2);
\draw[digon,blue!65!black] (t1)--(f2);\draw[digon,blue!65!black] (f1)--(t2);
\node[font=\small,align=center] at (.85,-.65) {(a) Consecutive occurrences\\of one variable};
\begin{scope}[shift={(4.5,0)}]
\node[vertex] (f) at (0,0) {$f_1$};\node[vertex] (t) at (1.25,1.1) {$t_2$};\node[vertex] (g) at (2.5,0) {$f_3$};
\draw[arc] (f)--(t);\draw[arc] (t)--(g);\draw[arc] (g)--(f);
\node[font=\small,align=center] at (1.25,-.65) {(b) Clause cycle for\\$(x_1\vee\neg x_2\vee x_3)$};
\end{scope}
\end{tikzpicture}
\caption{The Boolean constraint graph. In (a), each black digon requires at least one deletion. At budget $L$, exactly one vertex of each black digon is deleted, and the blue digons enforce consistency. In (b), the clause cycle uses precisely the three falsifying vertices (the other vertices of the occurrence digons are omitted).}
\label{fig:boolean}
\end{figure}

For each clause $C$, we add a directed cycle through the vertices that represent the values falsifying its literal occurrences, in the order in which the occurrences appear in $C$. For a positive occurrence $i$, we use $f_i$, and for a negative occurrence $i$, we use $t_i$. See Fig.~\ref{fig:boolean}.

\begin{lemma}\label{lem:bool}
The graph $J(\Phi)$ contains $L$ vertex-disjoint directed cycles. Moreover, its feedback vertex sets of size $L$ are in one-to-one correspondence with satisfying assignments of the variables occurring in $\Phi$.
\end{lemma}
\begin{proof}
The $L$ occurrence digons give the cycle packing. Let $X$ be a feedback vertex set of size $L$. Since the $L$ occurrence digons are pairwise vertex-disjoint, $X$ contains exactly one endpoint of each. Suppose two consecutive occurrences $i,j$ of the same variable encode different truth values. Then either $t_i$ and $f_j$ both survive or $f_i$ and $t_j$ both survive. In either case, a consistency digon survives, contradicting that $X$ is a feedback vertex set. Thus all occurrences of each variable encode the same truth value. If some clause is false, then its clause cycle survives. Conversely, fix a satisfying assignment of $\Phi$. For each occurrence $i$, we delete $f_i$ if its variable is true and $t_i$ if its variable is false. No arc of an occurrence or consistency digon survives. The remaining arcs lie in vertex-disjoint clause cycles, each broken by a deletion because every clause has a true literal. Thus the remaining graph is acyclic.
\end{proof}

\section{Reduction from Set Cover}
We reduce from the following problem.
\begin{afterethproblem}{\SC}
\textbf{Input.} A universe $U$, a family $\mcF\subseteq 2^U$, and a nonnegative integer $\ell$.\\
\textbf{Question.} Do at most $\ell$ members of $\mcF$ cover $U$?\\
\textbf{Parameter.} $n\coloneqq |U|$.
\end{afterethproblem}
If $U=\emptyset$, the instance is a yes-instance. If $U\neq\emptyset$ and either $\ell=0$ or $\mcF=\emptyset$, it is a no-instance. If $\ell>n$, the instance is a yes-instance exactly when $\bigcup_{S\in\mcF} S=U$, since choosing one set containing each element gives a cover of size at most $n$. For these cases, we use budget $K=1$. For a yes-instance, we output one directed $4$-cycle, and for a no-instance, we output two vertex-disjoint directed $4$-cycles. In either case, we supply one cycle as the packing. For the feedback vertex set of size two, we take two vertices of the sole cycle in the yes-instance and one vertex of each cycle in the no-instance. For each cycle $v_1v_2v_3v_4v_1$, the bags $\{v_1,v_2,v_3\}$ and $\{v_1,v_3,v_4\}$ give a path decomposition of width two. In the no-instance, we concatenate the two decompositions. Henceforth, assume $1\leq\ell\leq n$ and $\mcF\neq\emptyset$.

\paragraph{Reduction.} Given $(U,\mcF,\ell)$, we construct an instance $(D,K)$ of \DFVS\ as follows. Let $h\coloneqq\lceil\log_2|\mcF|\rceil$. Since $|\mcF|\leq 2^n$, we have $h\leq n$. We list the members of $\mcF$ as $S_1,\ldots,S_{2^h}$, repeating one member as needed to fill the list. For each $t\in[\ell]$, we construct a vertex-disjoint copy $H_t$ of the selector of height $h$ from Section~3, with root $r_t$ and designated leaves $w_1^t,\ldots,w_{2^h}^t$. Leaf $w_i^t$ represents choosing $S_i$ in position $t$. Since $U\neq\emptyset$, any cover with fewer than $\ell$ sets can fill all $\ell$ positions by repeating one of its sets.

For each $e\in U$ and $t\in[\ell]$, we introduce a Boolean variable $a_{e,t}$. Setting $a_{e,t}$ to true will require the set chosen in position $t$ to contain $e$. We also introduce a \emph{bypass variable} $s$ and define
\[
\Phi \coloneqq  (\neg s\vee \neg s)\ \wedge\ \bigwedge_{e\in U}(s\vee a_{e,1}\vee\cdots\vee a_{e,\ell}).
\]
The first clause forces $s$ to be false. We write $\neg s$ twice so that this clause has two literal occurrences, as required by the construction of $J(\Phi)$ in Section~4. Thus, for each $e\in U$, at least one of $a_{e,1},\ldots,a_{e,\ell}$ must be true in every satisfying assignment. The $n$ coverage clauses contribute $\ell+1$ literal occurrences each, and the first clause contributes two, giving $L\coloneqq n(\ell+1)+2$.

\begin{figure}[t]
\centering
\begin{tikzpicture}[x=1cm,y=1cm]
\node[vertex] (r) at (0,1.65) {$r_t$};
\node[vertex] (w) at (0,-.2) {$w_i^t$};
\draw[arc,dashed] (r)-- node[right,font=\small] {reachability} (w);
\node[draw,rounded corners,inner sep=7pt,fit=(r)(w),label=above:{$H_t$}] (H) {};
\node[vertex] (q) at (4.5,.7) {$q_{e,t}$};
\node[draw,rounded corners,inner sep=8pt,fit=(q),label=above:{$J(\Phi)$}] (J) {};
\draw[arc] (q.north west) to[bend right=15] (r.east);
\draw[crossarc] (w.east) to[bend right=15] node[below,font=\small] {if $e\notin S_i$} (q.south west);
\end{tikzpicture}
\caption{The interface between a selector and the Boolean constraint graph. A surviving vertex $q_{e,t}$ and a reachable leaf $w_i^t$ form a directed cycle with $r_t$ if $e\notin S_i$. Dashed arrows denote paths, not additional arcs.}
\label{fig:overview}
\end{figure}
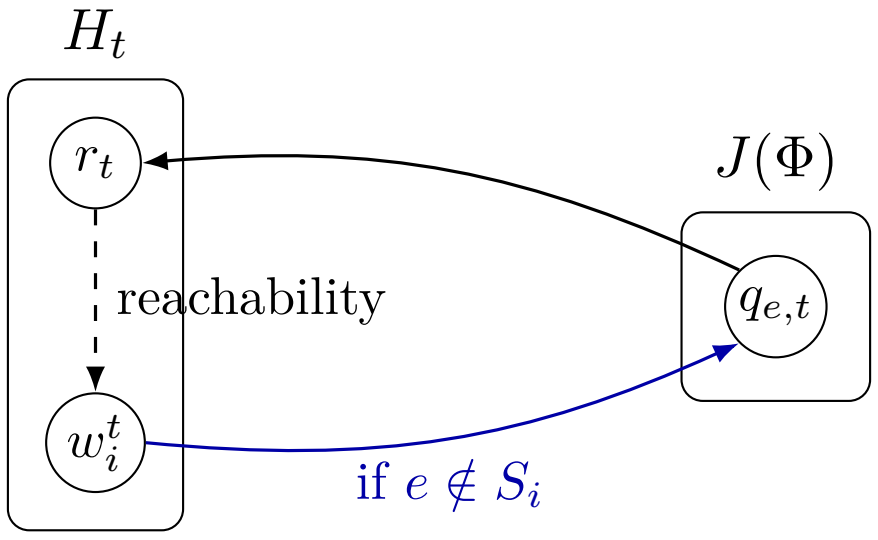

Let $J\coloneqq J(\Phi)$ be the Boolean constraint graph from Section~4. We construct $D$ from the disjoint union of $J,H_1,\ldots,H_\ell$. For each $e\in U$ and $t\in[\ell]$, let $q_{e,t}$ be the vertex of $J$ representing true for the unique occurrence of $a_{e,t}$. We add the arc $q_{e,t}\to r_t$ and, for every $i\in[2^h]$ with $e\notin S_i$, the arc $w_i^t\to q_{e,t}$. See Figure~\ref{fig:overview}.

Each of the $\ell$ selectors contributes $5h$ pairwise vertex-disjoint directed cycles, and $J$ contributes its $L$ occurrence digons. Since $J,H_1,\ldots,H_\ell$ have disjoint vertex sets, these cycles form a packing in $D$. We set the deletion budget equal to the size of this packing,
\[
K\coloneqq 5h\ell+L=5h\ell+n(\ell+1)+2\leq 6n^2+n+2,
\]
where the inequality follows from $h\leq n$ and $\ell\leq n$. Since $2^h\leq 2|\mcF|$, the graph $D$ and the cycle packing can be constructed in polynomial time.

\begin{lemma}\label{lem:equiv}
The instance $(U,\mcF,\ell)$ is a yes-instance of \SC\ if and only if $D$ has a feedback vertex set of size at most $K$.
\end{lemma}
\begin{proof}
In the forward direction, suppose that $S_{i_1},\ldots,S_{i_\ell}$ cover $U$, where repetitions are allowed. For each $t\in[\ell]$, let $X_t$ be the selector solution from Lemma~\ref{lem:selector} that leaves only the leaf $w_{i_t}^t$ reachable. Set $s$ to false, and set $a_{e,t}$ to true exactly when $e\in S_{i_t}$. Because the chosen sets cover the universe, this assignment satisfies $\Phi$. Let $Y$ be the corresponding size-$L$ feedback vertex set in $J$ given by Lemma~\ref{lem:bool}, and define
\[
X \coloneqq  Y \cup \bigcup_{t\in[\ell]} X_t.
\]
Then $|X|=K$.

Each selector and the Boolean gadget are acyclic after deleting $X$. If a directed cycle in $D-X$ meets both a selector and $J$, then in some selector $H_t-X$ it enters at $r_t$ and leaves through a leaf reachable from $r_t$, namely the unique leaf $w_{i_t}^t$. The only arcs from this leaf to $J$ go to vertices $q_{e,t}$ with $e\notin S_{i_t}$. But then $a_{e,t}$ is false, so the vertex $q_{e,t}$ was deleted in $Y$. Hence no directed cycle survives, and $X$ is a feedback vertex set.

In the reverse direction, suppose that $X$ is a feedback vertex set of $D$ with $|X|\leq K$. The explicit packing consists of the $L$ occurrence digons in $J$ together with the $5h$ cycles in each selector, so in fact $|X\cap V(J)|=L$ and $|X\cap V(H_t)|=5h$ for every $t\in[\ell]$. For each $t\in[\ell]$, we choose a leaf $w_{i_t}^t$ reachable from $r_t$ in $H_t-X$. Such a leaf exists by Lemma~\ref{lem:selector}. Since $X\cap V(J)$ is a feedback vertex set of $J$ of size $L$, Lemma~\ref{lem:bool} gives a satisfying assignment of $\Phi$. In particular, the clause $(\neg s\vee\neg s)$ forces $s$ to be false. Therefore, for every $e\in U$, some variable $a_{e,t}$ is true, so the corresponding vertex $q_{e,t}$ survives.

If $e\notin S_{i_t}$, then by construction there is an arc $w_{i_t}^t\to q_{e,t}$. Together with the path from $r_t$ to $w_{i_t}^t$ in $H_t-X$ and the arc $q_{e,t}\to r_t$, this gives a directed cycle in $D-X$, impossible. Hence $e\in S_{i_t}$. Since this holds for every element $e$, the sets $S_{i_1},\ldots,S_{i_\ell}$ cover $U$.
\end{proof}

\begin{lemma}\label{lem:cert}
A feedback vertex set of $D$ of size $K+1$ can be constructed in polynomial time.
\end{lemma}
\begin{proof}
For each $t\in[\ell]$, we use Lemma~\ref{lem:selector} to construct a feedback vertex set $X_t$ of $H_t$ of size $5h$ such that $w_1^t$ is the only leaf reachable from $r_t$ in $H_t-X_t$. In the Boolean gadget, we use the truth assignment $s=\mathrm{true}$ and $a_{e,t}=\mathrm{false}$ for all $e,t$. This assignment falsifies only the clause $(\neg s\vee\neg s)$, whose clause cycle is a digon. The assignment specifies one deletion in each occurrence digon and leaves no arc of a consistency digon. We delete one additional endpoint of the surviving clause digon. Every clause cycle is now broken, so the remaining Boolean graph is acyclic. Every vertex $q_{e,t}$ was deleted, so no arc from $J$ to a selector survives. The union of the sets $X_t$ and the deleted vertices of $J$ is therefore a feedback vertex set of $D$. Its size is $5h\ell+L+1=K+1$. By Lemma~\ref{lem:selector}, the sets $X_t$ can be constructed in $\OO(\ell 2^h)$ total time, and the $L+1$ deletions in $J$ can be listed in $\OO(L)$ time. Since $2^h\leq 2|\mcF|$, the construction takes polynomial time.
\end{proof}

The packing of $K$ directed cycles and Lemmas~\ref{lem:equiv} and~\ref{lem:cert} imply that the optimum is exactly $K$ for yes-instances and $K+1$ for no-instances.

\begin{lemma}\label{lem:widthD}
A path decomposition of the underlying graph of $D$ of width at most $5K$ can be constructed in polynomial time. Moreover, if $M\coloneqq V(J)$, then $|M|=2L$ and $\pw(D-M)\leq 24h$.
\end{lemma}
\begin{proof}
The graph $D-M$ is the disjoint union of the selectors. By Lemma~\ref{lem:pw}, each selector has pathwidth at most $24h$, and concatenating the decompositions preserves this bound. Since $J$ has two vertices for each of the $L$ literal occurrences, $|M|=2L$. We add $M$ to every bag of the concatenated decomposition. This covers every edge incident with $M$, and each vertex of $M$ appears in every bag. The resulting decomposition has width at most $24h+2L\leq 5K$, since $K=5h\ell+L$ and $\ell\geq 1$. By Lemma~\ref{lem:pw}, we can construct the selector decompositions in polynomial time. Concatenating them and adding $M$ to every bag also takes polynomial time.
\end{proof}

\section{Degree reduction}
To complete the proof of Theorem~\ref{thm:main}, we transform the digraph from Section~5 into a bipartite oriented graph of maximum total degree at most three. The transformation preserves the minimum feedback vertex set size and the sizes of the supplied feedback vertex set and cycle packing, while bounding the width of the output decomposition in terms of the input width. We give the construction for an arbitrary loopless digraph $D$ supplied with a path decomposition of width $p$ of its underlying undirected graph.

\paragraph{Construction.} We first construct a digraph $D_1$. We assign each arc of $D$ to a bag containing both endpoints. We process the bags from left to right and the arcs assigned to each bag in an arbitrary order. For each vertex $v$, let $a_v$ and $b_v$ be its indegree and outdegree, respectively. We replace $v$ by a \emph{central vertex} $c_v$, \emph{incoming ports} $i^v_1,\ldots,i^v_{a_v}$ ordered by the processing order of the incoming arcs, and \emph{outgoing ports} $o^v_1,\ldots,o^v_{b_v}$ ordered by the processing order of the outgoing arcs. We add the directed paths
\[
 i^v_1\to\cdots\to i^v_{a_v}\to c_v
 \quad\text{and}\quad
 c_v\to o^v_{b_v}\to\cdots\to o^v_1,
\]
omitting the corresponding path when there are no ports of its type. Each original arc $u\to v$ is replaced by an arc from its outgoing port at $u$ to its incoming port at $v$.

We obtain $D'$ by subdividing each arc of $D_1$ once, using a distinct subdivision vertex for each arc.

\paragraph{Construction time.} Let $B_1,\ldots,B_q$ be the supplied bags. In one scan, we record the first bag containing each vertex. For every arc $u\to v$, the later of the two first bags contains both endpoints, since their bag intervals intersect. We assign each arc to that bag and process the bags in order. Each arc contributes two ports and a constant number of arcs and subdivision vertices, so we construct $D'$ in $\mathcal{O}(q+\sum_{i=1}^{q}|B_i|+|V(D)|+|A(D)|)$ time.

\begin{lemma}\label{lem:degree}
Let $D'$ be the digraph constructed above from a loopless digraph $D$ and a path decomposition of width $p$ of its underlying graph. Then $D'$ is a bipartite oriented graph of maximum total degree at most three, and its underlying graph admits a path decomposition of width at most $2p+4$ that can be constructed in polynomial time. Moreover, the following properties hold.
\begin{enumerate}
\item The minimum feedback vertex set sizes of $D$ and $D'$ are equal.
\item Every supplied feedback vertex set of $D$ can be transformed in polynomial time into a feedback vertex set of $D'$ of the same size.
\item Every supplied packing of vertex-disjoint directed cycles in $D$ can be transformed in polynomial time into a packing of the same size in $D'$.
\end{enumerate}
\end{lemma}
\begin{proof}
Each vertex gadget induces a DAG. Every traversal entering a gadget through an external arc and leaving it through an external arc passes through its central vertex. Thus directed cycles of $D$ lift to directed cycles of $D_1$, and a directed cycle of $D_1$ projects to a nonempty directed closed walk of $D$. Replacing each vertex of a feedback vertex set of $D$ by its central vertex gives a feedback vertex set of $D_1$. Conversely, given a feedback vertex set of $D_1$, we select the vertices of $D$ whose gadgets contain a deleted vertex. If a directed cycle survived in $D$ after this deletion, its lift would survive in $D_1$, a contradiction. The new set has size no larger than the original one. Lifts of vertex-disjoint cycles are vertex-disjoint, since they use disjoint vertex gadgets.

We construct a path decomposition of $D_1$ while sweeping the original decomposition. At each step, for every active original vertex we keep its most recently introduced incoming port and its most recently introduced outgoing port, if they exist. When processing an arc, we introduce its two ports while retaining the previous ports for its endpoints. We then forget the replaced previous ports. This covers both the external arc and the relevant path arcs between consecutive ports. When an original vertex ceases to be active, we introduce its central vertex, cover the arcs to the final ports, and then forget its gadget. Each gadget vertex is present on a contiguous interval. The original decomposition can be swept by first forgetting vertices that leave a bag and then introducing vertices that enter the next bag. At every step at most $p+1$ original vertices are active. The new bags contain at most $2(p+1)+2$ vertices, so the width is at most $2p+3$.

The underlying graph of $D'$ is bipartite, with one part consisting of the vertices of $D_1$ and the other consisting of the subdivision vertices. Each subdivision vertex has one incoming and one outgoing arc with distinct neighbors, so $D'$ is oriented. In $D_1$, each port has total degree at most three and each central vertex has total degree at most two. Subdivision preserves these degrees, so $D'$ has maximum total degree at most three. Every directed cycle of $D_1$ lifts to a directed cycle of $D'$, and each directed cycle of $D'$ contracts to a directed cycle of $D_1$. A feedback vertex set of $D_1$ remains one in $D'$. Conversely, a feedback vertex set of $D'$ maps to one of $D_1$ by replacing every deleted subdivision vertex by the tail of its original arc, and retaining every deleted original vertex. This operation does not increase the size. Vertex-disjoint cycle packings lift with the same cardinality.

For each subdivided arc, we choose a bag of the decomposition of $D_1$ containing its endpoints and insert a copy of that bag augmented by its subdivision vertex. If several arcs use the same bag, we insert one augmented copy per arc. This increases the width by at most one and preserves the interval property. The resulting width is at most $2p+4$.
\end{proof}

\begin{proof}[Proof of Theorem~\ref{thm:main}]
Lemmas~\ref{lem:equiv}, \ref{lem:cert}, and~\ref{lem:widthD} give, from a set-cover instance with parameter $n$, an equivalent instance of \dfvs\ with budget $K\leq 6n^2+n+2$, together with a packing of $K$ vertex-disjoint directed cycles, a feedback vertex set of size $K+1$, and a path decomposition of width at most $5K$. Applying Lemma~\ref{lem:degree} preserves the optimum, both certificates, and the budget, while producing a bipartite oriented graph of maximum total degree three and a path decomposition of width at most $10K+4$. Every step runs in polynomial time. Therefore we obtain a polynomial parameter transformation from \SC\ parameterized by universe size, and the target problem is $\WK$-hard.
\end{proof}

\section{Further consequences}

Lokshtanov et al.~\cite{LRSSZ} proved that, for each fixed positive integer
$\eta$, \dfvs\ has a polynomial kernel when the input includes a vertex set
$M$ whose removal leaves an underlying undirected graph of treewidth at
most $\eta$, and the
parameter is $k+|M|$. How does the size bound depend on $\eta$ when the
width is allowed to vary?

Consider \dfvs\ on inputs $(D,k,M)$, where $D$ is a digraph, $k$ is the
deletion budget, and $M\subseteq V(D)$ is a given vertex set. The question
is whether $D$ has a feedback vertex set of size at most $k$. The set $M$
enters only through the parameter. Let $p=\pw(D-M)$ be the pathwidth of the underlying undirected graph after
deleting $M$.

\begin{corollary}\label{cor:mod}
 Parameterized by $k+|M|+p$ as described above, \dfvs\ is $\WK$-hard and
admits no polynomial compression unless
$\mathsf{NP}\subseteq\mathsf{coNP}/\mathsf{poly}$, even when $M=\emptyset$.
\end{corollary}

\begin{proof}
Given a \SC\ instance, construct $(D,k)$ by Theorem~\ref{thm:main} and
output $(D,k,\emptyset)$. The answer is unchanged. The theorem gives a
path decomposition of $D$ of width at most $10k+4$, so $k+|M|+p\leq 11k+4$.
Since $k$ is polynomially bounded in the universe size, this is a
polynomial parameter transformation. The hardness and compression lower
bound follow as in Corollary~\ref{cor:main}.
\end{proof}

Thus, under the stated assumption, no polynomial-time compression has a
size bound polynomial in $k+|M|+\eta$ uniformly over all $\eta$, even if
$D-M$ has pathwidth at most $\eta$. The corollary leaves open a size
bound of the form $f(\eta)(k+|M|+1)^c$ with $c$ independent of $\eta$.

A \emph{feedback arc set} is a set of arcs whose deletion makes the
digraph acyclic. The next corollary transfers the one-unit gap to arc
deletion. The given cycles force at least $k$ arc deletions, while the
given feedback arc set shows that $k+1$ suffice.

\begin{corollary}
{\sc Directed Feedback Arc Set} parameterized by the deletion budget $k$
is $\WK$-hard and admits no polynomial compression unless
$\mathsf{NP}\subseteq\mathsf{coNP}/\mathsf{poly}$. Both conclusions hold
even when the input includes $k$ pairwise arc-disjoint directed cycles and
a feedback arc set of size $k+1$.
\end{corollary}

\begin{proof}
Let $(D,k)$ be an instance produced by Theorem~\ref{thm:main}. Replace each
vertex $v$ by a \emph{splitting arc} $v_{\mathrm{in}}\to v_{\mathrm{out}}$
and each arc $u\to v$ by $u_{\mathrm{out}}\to v_{\mathrm{in}}$. Every
directed cycle of $D$ lifts to a directed cycle in the new graph.
Conversely, every directed cycle in the new graph alternates between the
two types of arcs. Contracting its splitting arcs recovers a directed
cycle of $D$.

A feedback vertex set $X$ of $D$ therefore gives a feedback arc set of
size $|X|$ by taking the splitting arc of each vertex in $X$. For the
reverse direction, let $F$ be a feedback arc set in the new graph.
For each splitting arc in $F$, take its original vertex, and for each arc
$u_{\mathrm{out}}\to v_{\mathrm{in}}$ in $F$, take $u$. The resulting
set has size at most $|F|$ and meets every directed cycle of $D$, since
a cycle avoiding it would lift to a cycle avoiding $F$.

The reduction preserves $k$. The given vertex-disjoint cycles lift to
arc-disjoint cycles, and the given feedback vertex set of size $k+1$
yields a feedback arc set of the same size. The two lower bounds now
follow from Theorem~\ref{thm:main} and Corollary~\ref{cor:main}.
\end{proof}

\section{Concluding remarks}
This paper resolves a long-standing open problem in parameterized algorithms by showing that \DFVS, parameterized by solution size admits no polynomial kernel unless $\mathsf{NP}\subseteq\mathsf{coNP}/\mathsf{poly}$. One immediate extension gives the same lower bounds on strongly connected Eulerian digraphs, using the standard reduction to Eulerian \dfvs.\footnote{See Magnus Wahlstr\"om, \href{https://doi.org/10.1007/978-3-319-71840-8_4}{\emph{Euler Digraphs}}, Lemma~4.4.1.} We balance the degrees by adding paths to and from a new vertex $z$, join each already balanced component to $z$ by a digon at a vertex of total degree at most two, and add a digon between $z$ and a fresh vertex. Every new cycle passes through $z$, and the last digon is disjoint from the original graph. Thus the optimum and the size of the given packing both increase by one. Every vertex of the digraph constructed in Section~6 has indegree and outdegree at most two, and balancing an imbalanced vertex raises the smaller degree to the larger. Subdividing every arc once gives a bipartite oriented graph in which only $z$ can have total degree greater than four.


\section*{AI disclosure}
The authors used GPT 6.2 Astra to help develop the selector and the Boolean construction and to assist with drafting and revising the manuscript.

\end{document}